%% file: main.tex
\documentclass[letterpaper,twocolumn,10pt]{article}
\usepackage{usenix2019_v3}

\input{commands}

\begin{document}

\date{}

\title{\Large \bf \sys: An Agent-Native Interface for Cloud Infrastructure Management}

\author{
{\rm
Zhenning Yang$^{1}$ \hspace{2mm}
Minghao Li$^{2}$ \hspace{2mm}
Kaden Gruizenga$^{1}$ \hspace{2mm}
Yiming Qiu$^{2}$ \hspace{2mm}
Hui Guan$^{3,4}$ \hspace{2mm}
Ang Chen$^{1}$
}\\[2mm]
$^{1}$University of Michigan \quad
$^{2}$The University of Hong Kong \\
$^{3}$University of Massachusetts Amherst \quad
$^{4}$Amazon Web Services
}

\maketitle

\begin{abstract}
\input{abstract3}
\end{abstract}

\input{intro8}
\input{background7}
\input{design6}
\input{evaluation3}
\input{discussion}
\input{related}
\input{conclusion}

\bibliographystyle{plain}
\bibliography{refs}

\end{document}

%% file: commands.tex
\usepackage{graphicx}
\usepackage{subcaption} 
\usepackage{tikz}
\usepackage{amsmath}
\usepackage{booktabs}
\usepackage{multirow}
\usepackage{array}
\usepackage{xspace}
\usepackage{textcomp}   
\usepackage{listings}   
\usepackage[listings,skins]{tcolorbox}  
\usepackage{pmboxdraw}  
\usepackage{tabularx}
\usepackage{enumitem}   
\setlist{leftmargin=1.6em, topsep=3pt, partopsep=0pt, itemsep=1pt, parsep=0pt}
\usepackage{algorithm}  
\usepackage[noend]{algpseudocode}
\usepackage{xurl}
\usepackage{hyperref}

\newcommand{\sys}{\textsc{CloudFS}\xspace}

\DeclareUrlCommand\api{\urlstyle{tt}}
\newcommand{\code}[1]{\texttt{#1}}

\newcommand{\plink}[1]{\footnote{\url{#1}}}
\definecolor{codebg}{gray}{0.96}          
\definecolor{codeframe}{gray}{0.55}       
\definecolor{codetitlebg}{gray}{0.87}     
\definecolor{codegray}{gray}{0.30}        
\definecolor{codeaccent}{RGB}{0,70,160}   
\definecolor{codestring}{RGB}{0,96,48}   
\definecolor{codehl}{RGB}{184,16,16}      

\lstdefinestyle{plain}{
  basicstyle=\ttfamily\fontsize{7.5}{9.2}\selectfont,
  columns=fullflexible,
  keepspaces=true,
  showstringspaces=false,
  upquote=true,
  breaklines=true,
  breakindent=0pt,
  postbreak=\mbox{\textcolor{codegray}{$\hookrightarrow$}\space},
  aboveskip=0pt,
  belowskip=0pt,
  commentstyle=\color{codegray},
  stringstyle=\color{codestring},
  keywordstyle=\color{codeaccent},
  moredelim=[is][\color{codehl}]{(*}{*)},
}

\lstdefinestyle{shell}{
  style=plain,
  morecomment=[l]{\#\ },
  literate={\\\$\ }{{\textcolor{codeaccent}{\$}\ }}2
           {\\\$}{{\$}}1
           {\\\#}{{\#}}1
           {\$\ }{{\textcolor{codeaccent}{\$}\ }}2,
}

\lstdefinestyle{hcl}{
  style=plain,
  morecomment=[l]{\#},
  morestring=[b]",
  morekeywords={resource,data,module,variable,output,provider,import,
    locals,terraform},
}

\lstdefinestyle{json}{
  style=plain,
  morestring=[b]",
}

\lstdefinestyle{tree}{
  style=plain,
  morecomment=[l]{\#},
  literate={+-}{{\textcolor{codeframe}{\textSFviii\textSFx}}}2
           {`-}{{\textcolor{codeframe}{\textSFii\textSFx}}}2
           {|}{{\textcolor{codeframe}{\textSFxi}}}1,
}

\lstdefinestyle{python}{
  style=plain,
  language=Python,
}

\tcbset{codeboxbase/.style={
  enhanced,
  listing only,
  colback=codebg,
  colframe=codeframe,
  boxrule=0.4pt,
  arc=1.5pt,
  boxsep=0pt,
  left=4pt, right=4pt, top=3pt, bottom=3pt,
  colbacktitle=codetitlebg,
  coltitle=black,
  fonttitle=\sffamily\bfseries\footnotesize,
  toptitle=2pt, bottomtitle=2pt,
  titlerule=0.4pt,
  before skip=5pt, after skip=5pt,
}}

\newtcblisting{shellbox}[1]{codeboxbase,
  listing options={style=shell}, title={#1}}
\newtcblisting{codebox}[2][plain]{codeboxbase,
  listing options={style=#1}, title={#2}}

%% file: abstract3.tex
AI agents are increasingly used to manage live cloud infrastructure, where mistakes can disrupt services or destroy data.
Reliable management requires discovering existing infrastructure, keeping that view current, and managing every operation, yet current cloud interfaces leave all of it to the agent.
CLIs expose thousands of service-specific operations that execute immediately, and infrastructure-as-code tools see only the resources declared in their configurations.

We present \sys, an agent-native cloud management interface that shifts infrastructure discovery, state maintenance, and operation management into the interface itself.
\sys projects cloud resources into a unified hierarchical view: each resource is a directory holding its configuration and live state, and cross-resource dependencies are exposed through symbolic links and relationship queries.
Agents and human operators explore and manage infrastructure through familiar shell commands (\code{ls}, \code{cat}, \code{rm}) and a small set of cloud-specific commands.
Behind this view, \sys keeps the part of the infrastructure an agent is working in fresh and reports when it changes, and it stages, validates, and tracks every write operation.
Evaluation across three DevOps benchmarks shows that agents using \sys achieve more comprehensive infrastructure discovery, higher task success rates, and greater robustness to concurrent infrastructure changes than those using existing cloud interfaces.


%% file: intro8.tex
\section{Introduction}
\label{sec:intro}

Cloud infrastructure is the backbone of modern services and applications.
As cloud environments grow in scale and complexity, AI agents are increasingly used to inspect, configure, and manage them.
Major cloud providers now integrate agents into their platforms~\cite{aws-devops-agent,aws-q,azure-copilot,gcp-gemini}, while recent research explores their use in infrastructure management and incident response~\cite{shetty2024building,AIOpsLab_mlsys25,cloudagent_vision,cloudweaver,iaceval}.

\suppressfloats[t]
\begin{figure}[t]
    \centering
    \includegraphics[width=\columnwidth]{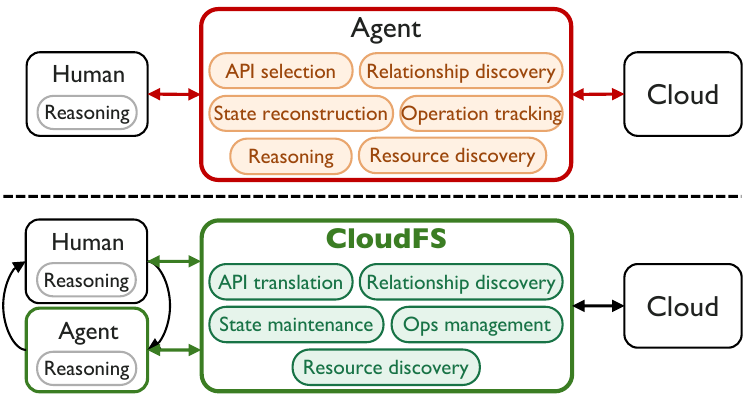}
    \caption{
    Existing interfaces leave API selection, infrastructure discovery, state maintenance, and operation tracking to the agent (top). 
    \sys shifts these responsibilities to the interface, allowing the agent to focus on reasoning (bottom).
    }
    \label{fig:workflow}
\end{figure}

However, giving agents control over live infrastructure carries substantial risks: their mistakes can disrupt services and destroy data.
In recent incidents, agents created duplicate cloud resources, misconfigured services, and deleted production infrastructure during troubleshooting~\cite{replit_incident, Grigorev_2026, gemini2026incident, pocketos2026}.
Empirical studies trace many such failures to incomplete exploration of the infrastructure~\cite{kim2026rca,jha2025itbench,gao2026infrabench}: for example, agents reported AWS EBS volumes as deleted once they disappeared from resource listings, overlooking a Recycle Bin retention rule that kept them intact and billable~\cite{cloudopsbench}.

Reliable cloud management places three requirements on an agent. 
First, \emph{infrastructure discovery}: the agent must select the right APIs to find which resources exist, how they are configured, and how they depend on one another across services.
Second, \emph{state maintenance}: other users and controllers change the cloud while the agent works~\cite{cloudgym}, so the agent must detect when its earlier observations no longer hold.
Third, \emph{operation management}: agents must validate changes before execution, track asynchronous operations~\cite{ghoshal-etal-2026-scaling}, and verify their effects on the cloud infrastructure.

Existing cloud management interfaces leave all three requirements to the agent and human operator (Figure~\ref{fig:workflow}).
CLIs and their wrappers expose one API operation per command: the agent must already know which of thousands of operations to call to find a resource, and must stitch relationships together from many independent outputs.
SQL and graph interfaces~\cite{steampipe,stackql,fixinventory} answer only queries written against a tool-specific data model, so the agent must learn that model and its query language before it can explore.
Infrastructure-as-code (IaC) frameworks~\cite{terraform,pulumi} primarily manage resources declared in their configurations, rather than exposing the entire live infrastructure, and their declarative model does not naturally support on-demand queries or imperative changes to individual resources.
None of these interfaces tells the agent that an observation it read has since changed or that a submitted change never took effect.
State and operation history live only in the agent's context, where one missed relationship or forgotten write becomes the failures above.
Tooling built for agents does not close this gap.
Cloud MCP servers~\cite{awsmcp,ghoshal-etal-2026-scaling} wrap the same API operations as tools, and skills document how to call them: both improve how the agent invokes an API, but neither holds cloud state, so neither can tell the agent what exists, what has changed, or what a write did.

Our central insight is that \emph{the management interface itself should maintain a navigable and accurate view of live infrastructure and track the lifecycle of cloud operations}.
To this end, we present \sys, an agent-native cloud interface that projects live infrastructure into a unified hierarchical view operated through familiar shell commands (\code{ls}, \code{cat}, \code{rm}) and a small set of cloud-specific commands.
For discovery, services, resource types, and resources form a directory tree, each resource's configuration and sub-resources are files and subdirectories, and relationships---such as a retention rule governing a volume---are symbolic links and relationship queries; agents explore by listing, reading, and following links, without knowing service-specific discovery APIs in advance.
Each listing states its coverage, so the agent can tell an absent resource from one not yet fetched.
For state maintenance, \sys marks stale observations and, through \emph{context invalidation}, notifies the agent when an output it has already read goes out of date.
For operation management, the agent decides what to change and when to apply it, staging and revising changes that \sys validates before execution.

Supporting this interface raises three systems challenges.
\textbf{(1) Projecting heterogeneous infrastructure into a navigable view} requires handling resource models and relationships that differ across services.
\sys maps resources to canonical paths and derives direct and reverse relationships from resource metadata and policies collected across services.
\textbf{(2) Keeping agents' partial view of cloud state relevant and current} is hard because fetching the entire environment is costly, fetching everything on demand delays exploration, and infrastructure changes can invalidate earlier observations.
\sys uses an asynchronous read engine to balance locality, freshness, and discovery coverage within the available API budget, and invalidates outputs the agent has already read so that it can revise its reasoning.
\textbf{(3) Managing agents' changes to the cloud} is hard because cloud writes follow service-specific schemas, offer no staging step, and complete asynchronously, while the infrastructure they target may change before they run.
\sys generates editable operation templates from provider schemas, validates staged changes locally and against live state before submission, and journals each operation to track it to completion.

In this work, we make the following contributions:
\begin{itemize}
    \item We present \sys, an agent-native cloud interface that provides a unified hierarchical view and familiar shell operations for infrastructure discovery, state maintenance, and operation management across services.

    \item We design an asynchronous read engine that adaptively prefetches cloud state, makes observation freshness and coverage explicit, and proactively notifies agents when prior agent observations change.

    \item We design a write engine that generates schema-driven operation templates, validates and stages changes before execution, and tracks each operation to completion.
    
    \item We implement \sys for AWS and evaluate it across three DevOps benchmarks, demonstrating improvements in infrastructure discovery, task success, and robustness to concurrent changes.

\end{itemize}

%% file: background7.tex
\section{Background and Motivation}
\label{sec:background}
Existing cloud interfaces leave infrastructure discovery, state maintenance, and operation management to the agent.
We survey these interfaces (\S\ref{sec:bg-interfaces}), then examine what makes infrastructure discovery and state maintenance hard (\S\ref{sec:bg-hard}), and what makes operation management difficult (\S\ref{sec:bg-operations}).

\subsection{Cloud Management Interfaces}
\label{sec:bg-interfaces}

\begin{figure}[t]
    \centering
    \includegraphics[width=0.95\columnwidth]{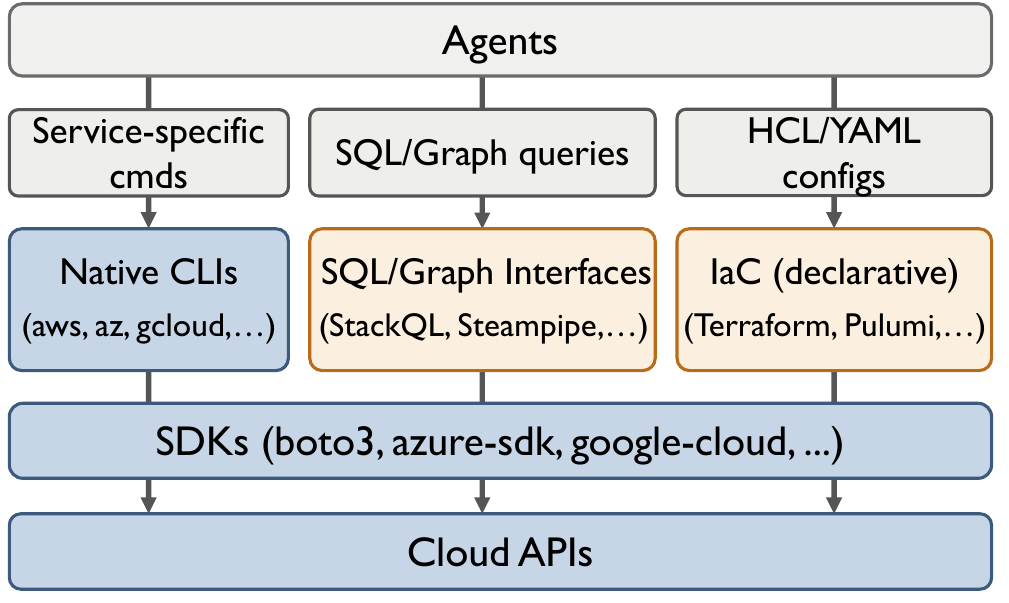}
    \caption{Existing cloud management interfaces layered over cloud APIs and SDKs:
    native CLIs, SQL and graph interfaces, and declarative IaC frameworks.}
    \label{fig:interfaces}
\end{figure}

As shown in Figure~\ref{fig:interfaces}, existing cloud interfaces layer over provider APIs and SDKs in three families.

\noindent \textbf{Native interfaces.}
Provider CLIs and SDKs mirror the service APIs: each command maps to one API operation, with service-specific verbs, filters, and identifier formats (bucket names in S3, volume IDs in EC2, queue URLs in SQS).
They reach any live resource, which makes them the default for incident diagnosis and targeted changes, and each call executes immediately and in isolation.

\noindent \textbf{SQL and graph interfaces.}
Steampipe and StackQL~\cite{steampipe,stackql} expose resources as SQL tables, one per resource type.
Fix Inventory~\cite{fixinventory} collects resources into a graph searched with its own query language, and provider services such as AWS Resource Explorer and AWS Config maintain an account-wide inventory.
These give one query interface across services but are mostly read-only.

\noindent \textbf{Infrastructure-as-Code (IaC).}
Terraform and Pulumi~\cite{terraform,pulumi,opentofu} take a declarative configuration of desired resources, compute a plan against a recorded state, and apply it in dependency order.
They manage only the resources declared in that configuration.

No family both exposes live infrastructure as a navigable view and manages the lifecycle of changes; the next two subsections show what this costs the agent.

\subsection{Discovering Live State}
\label{sec:bg-hard}


Before acting on an instruction such as \emph{``decommission the \code{pilot-data} storage''}, an agent must inspect live infrastructure.
Existing interfaces fall short in two ways: the agent sees only part of the infrastructure and cannot tell where its view ends, and what it has seen goes out of date without notice.

\looseness=-1
\noindent \textbf{Partial observability.} 
AWS alone spans 435 services and 19,492 API operations, an $11\times$ growth in a decade~\cite{awsapichanges}.
Worse, a resource's primary read API does not return all of its state: some is hidden \emph{across} services and some \emph{within} the resource.
This stems from API design: services evolve independently, and large sub-resource collections, such as S3 object versions, require additional API calls.
The APIs thus assume a caller that already knows what to ask for, which an agent exploring an unfamiliar account does not.
Within a resource, sub-resources sit behind separate calls.
An emptied S3 bucket lists nothing, yet its multipart uploads and object versions remain, so deletion fails or leaves billable data behind:
\input{code-examples/s3-empty-bucket}
\noindent
Across services, dependencies and policies are often recorded on only one side or matched dynamically through tags: \code{aws ec2 delete-volume} succeeds, yet a Recycle Bin rule matching the volume's tags retains it, and the rule never appears in the EC2 response.
The rule is a tag predicate evaluated at deletion time, so there is no stored reference for EC2 to return.
With a CLI, the agent must already know these calls; with SQL and graph tools, it must know which tables or joins to query; and IaC sees only declared resources: importing an existing one requires knowing its type and identifier upfront~\cite{lilac}.
Providers' own unification layers confirm the need, but these APIs have limitations for infrastructure discovery. AWS Cloud Control~\cite{cloudcontrol} gives uniform verbs across resource types, yet the caller must still name each type, some types are unsupported, and it serves about five requests per second; inventory services such as Resource Explorer~\cite{aws-resource-explorer} speed up discovery but lag live changes and omit detailed attributes.
Nor can the agent read everything since enumerating hundreds of resource types across regions is slow and rate-limited.
It therefore works from a \emph{partial view}, and no existing interface shows where that view ends: an empty or truncated result looks the same whether a resource is absent or was never fetched.

\looseness=-1
\noindent \textbf{Expiring observations.}
Live state keeps changing while the agent works: other users, controllers, and auto-scalers modify resources the agent has already read (\emph{drift}).
CLIs and SQL interfaces are thin layers over the cloud APIs: each command or query is translated into API calls when it is issued, and the layer keeps no record of what it returned.
Graph inventories answer from a snapshot collected earlier, which can be out of date when it is returned.
No existing cloud interface tracks what the agent has read, so none can report that it has since changed: the stale observation stays in the agent's context and misleads later reasoning.

To close this gap, the interface itself should project live resources, their sub-resources, and cross-service relationships into a unified, navigable hierarchy, label every observation with its freshness and coverage, and notify the agent of drift.

\subsection{Changing Live State}
\label{sec:bg-operations}

Existing cloud interfaces offer limited support for tasks that modify infrastructure state.

\looseness=-1
\noindent \textbf{Error-prone write operations.}
A valid write must conform to the service's schema and account for the target's current state, yet existing interfaces offer limited support for either.
\emph{Schema}: each command has its own arguments, types, and nesting, and each resource has its own rules for how other resources are referenced and which properties can change after creation.
The agent must construct each operation using its knowledge of service-specific APIs or consult external documentation.
Models write common operations well but are much less reliable on rarely used ones~\cite{cloudapibench}, and the API surface keeps growing after a model is trained (\S\ref{sec:bg-hard}).
Some updates require the agent to retrieve and modify the existing configuration before submitting it (e.g., adding a tag to an S3 bucket without overwriting its existing tags).
Updating multiple properties of a single resource may also require several API calls.
Beyond basic argument validation, errors can surface during execution.
If a script fails midway through a sequence of API calls, the agent must reason about the partially applied changes to determine what has taken effect and how to proceed.
\emph{Live state}: a request is built and submitted in one step, which suits an operator who has just inspected the target, but an agent works from state it read several steps earlier.
The call carries no record of what the agent read, so a write to a resource that has drifted since then still lands and can overwrite the other actor's change. 

Although IaC provides schema-based validation, it is poorly suited for modifying live resources not declared in the configuration.
First, the resource must be imported, with its type and identifier known upfront (\S\ref{sec:bg-hard}), and its whole configuration declared rather than just the change; agents often fail to author valid configurations, tripping over schemas, arguments, and implicit dependencies~\cite{iaceval}.
Second, IaC expresses desired state rather than actions, requiring ad hoc resource changes to be expressed as edits to persistent configurations.
Third, under drift~\cite{terraform_drift,nsync}, that configuration no longer matches the cloud, so the next \code{terraform plan} may propose overwriting legitimate live changes, such as closing an ingress port opened during incident response.

\noindent \textbf{Untracked operations.}
Cloud commands often return once the provider accepts a request, while the operation continues asynchronously in the cloud.
An agent reading the resource immediately afterward may not yet observe the intended changes, incorrectly conclude that the operation failed, and issue a redundant or conflicting request.
Existing interfaces leave agents responsible for tracking submitted operations and determining their eventual outcomes.
\input{code-examples/ec2-retry-duplicate}
\noindent
Audit logs such as CloudTrail~\cite{awscloudtrail} do record API events, but events arrive minutes later, potentially out of order~\cite{api_outoforder_aws, api_outoforder_azure}, and interleaved with unrelated cloud activity, making it difficult for agents to reconstruct their operation history.

To close this gap, the interface should let agents stage and validate changes against live state before they run, and track each operation to completion so that it can be retried safely or undone.
We next describe how \sys closes both gaps.

%% file: code-examples/s3-empty-bucket.tex
\begin{shellbox}{Emptying a bucket}
\$ aws s3 rm s3://pilot-data --recursive
delete: s3://pilot-data/ledger.csv
\$ aws s3 ls s3://pilot-data --recursive      # no output
\$ aws s3api list-multipart-uploads --bucket pilot-data
(*export.bin*)
\$ aws s3api list-object-versions --bucket pilot-data
(*ledger.csv*)
\end{shellbox}

%% file: code-examples/ec2-retry-duplicate.tex
\begin{shellbox}{Retrying a timed-out launch}
\$ aws ec2 run-instances --image-id ami-123
Read timeout on endpoint URL: "https://ec2..."
\$ aws ec2 run-instances --image-id ami-123    # retry
\$ aws ec2 describe-instances | grep InstanceId
(*"InstanceId": "i-111",*)
(*"InstanceId": "i-222",*)
\end{shellbox}

%% file: design6.tex
\section{\sys Design}
\label{sec:design}

\looseness=-1
\sys shifts three burdens from operators and AI agents to the interface itself: finding which resources exist and how they relate (\emph{infrastructure discovery}), keeping that picture current as the cloud changes (\emph{state maintenance}), and validating each change and following it from request to outcome (\emph{operation management}).
It exposes cloud infrastructure as a hierarchical resource view navigated and modified through a small set of shell commands.
A complete copy of the account is impractical to keep in sync with the live cloud. Instead, \sys maintains a \emph{partial view with explicit freshness and coverage}, kept freshest around the agent's working area. It fills the view as the agent explores, account-wide when a search asks for it, and then keeps what the agent has touched fresh. 

\begin{figure}[t]
  \centering
  \includegraphics[width=\columnwidth]{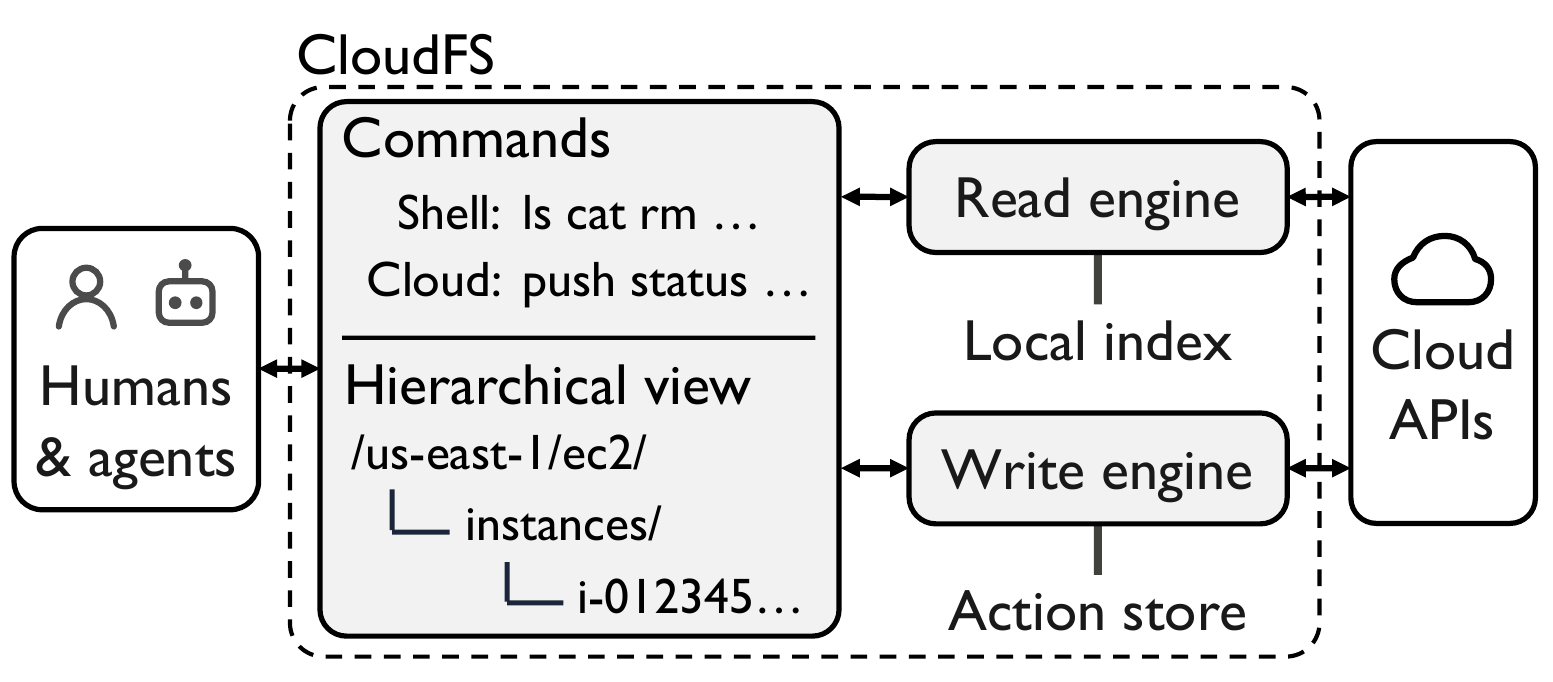}
  \caption{\sys overview. Humans and agents issue shell and cloud commands over a hierarchical view of cloud resources; the read engine and write engine mediate all cloud API calls, backed by a local resource index and an on-disk action store.}
  \label{fig:overview}
\end{figure}

\looseness=-1
As shown in Figure~\ref{fig:overview}, \sys comprises three components: a \emph{resource projection} that maps cloud resources and their relationships into a navigable hierarchy (\S\ref{sec:design-projection}), a \emph{read engine} that treats the agent's view as a cache of the cloud, filling and refreshing it within rate limits, labelling what is stale or missing, and invalidating outputs the agent has already read (\S\ref{sec:design-read}), and a \emph{write engine} that stages, validates, and tracks changes (\S\ref{sec:design-write}).


\looseness=-1
\noindent\textbf{Interactive shell and sessions.}
Operators and agents interact with \sys through a shell session that maintains a working directory, an in-memory \emph{resource index} of cloud observations, and an on-disk \emph{action store} of staged and executed writes.
As summarized in Table~\ref{tab:commands}, the interface combines familiar shell commands for read-only exploration (e.g., \code{ls}, \code{cat}, \code{grep}) with a small set of cloud-specific commands for relationship queries and change management.
An agent sends one command per tool call to the session, and each command prints plain text to standard output, so its results still compose with pipes and standard tools (e.g., \code{jq}) in the agent's own shell.

\input{tables/commands2}

\noindent \textbf{Interaction with the cloud.}
Because cloud APIs are remote, rate-limited, and asynchronous, the two engines mediate every call between the session and the live cloud: reads return observations labelled with their freshness and coverage (\S\ref{sec:design-read}), and writes are staged and validated locally and reach the cloud only through an explicit \code{push} (\S\ref{sec:design-write}).
In the background, refreshes detect out-of-band cloud changes made outside the current session, and context invalidation (\S\ref{sec:design-read}) reports them to the operator or agent.
Sessions are read-only by default; staging and \code{push} require a write-enabled session.

\subsection{Resource Projection}
\label{sec:design-projection}

The resource projection maps the cloud's dependency graph of heterogeneous resources (\S\ref{sec:bg-hard}) into a single uniform directory hierarchy that operators and agents can explore incrementally: listing a directory reveals its subdirectories, resource configurations, and cross-resource links, with no service-specific discovery APIs to know in advance.
To obtain a navigable tree without losing cross-service dependencies, \sys separates \emph{containment}, which gives every resource one canonical path, from \emph{cross-resource references}, which are overlaid on that tree as links and relationship queries.
Both are generated from declarative type definitions.

\looseness=-1
\noindent \textbf{Containment.}
Each resource has exactly one canonical directory path, \code{/<scope>/<service>/<type>/<name>}, where \code{<scope>} is a region (e.g., \code{us-east-1}) or \code{global} for regionless services such as IAM, and \code{<type>} is omitted for single-type services such as S3.
Each resource directory contains a \code{metadata.json} file with its schema-defined configuration, alongside dedicated subdirectories for sub-resources that require separate API calls—such as S3 \code{.versions/} and \code{.uploads/} (\S\ref{sec:bg-hard}).
\input{code-examples/namespace}
%
\noindent \textbf{Relationships.}
Cross-resource references are overlaid on the containment tree. 
Because cloud APIs typically record a dependency on only one of the related resources—or dynamically via tags and rules (\S\ref{sec:bg-hard})—\sys exposes relationships in two ways.
\emph{Direct links} are extracted from identifier fields in a resource's own metadata record and appear immediately as symbolic links inside the resource's directory at zero extra API cost.
Following a link navigates directly to the target resource's canonical path, and recursive traversals (\code{find}, \code{grep}) skip links to avoid cycles.
\emph{Reverse and derived relationships} identify other resources that reference or govern a target resource, through incoming foreign-key references and tag- or type-based rule predicates.
Because these depend on external records rather than the target's own metadata, the \code{rel} command evaluates them across the session's resource index without issuing blocking API calls and reports the matching fields or predicates:
\input{code-examples/rel-rbin}
\noindent
Every \code{rel} answer is marked as covering only the relationships indexed so far, and context invalidation (\S\ref{sec:design-read}) reports those that later reads uncover.

\noindent \textbf{Declarative resource mappings.}
Instead of implementing custom API wrappers for hundreds of services, \sys builds on the provider's \emph{uniform resource API} (e.g., AWS Cloud Control~\cite{cloudcontrol} or Azure Resource Manager~\cite{azrm}), which exposes standardized resource operations backed by machine-readable schemas.
To project resources into the hierarchy, \sys uses a declarative mapping for each resource type, specifying its directory path and, optionally, naming conventions, sub-resource directories, and relationship extraction rules.
Approximately 80\% of resource types require only a single-line mapping between a directory path and a provider resource type.
Relationship extraction rules are manually specified for about two dozen resource types.
These mappings establish the upper levels of the hierarchy before any API calls are issued, allowing direct path resolution without traversing parent directories and providing starting points for asynchronous background discovery (\S\ref{sec:design-read}).

\subsection{Read Engine}
\label{sec:design-read}
\begin{figure*}[t]
  \centering
  \includegraphics[width=\textwidth]{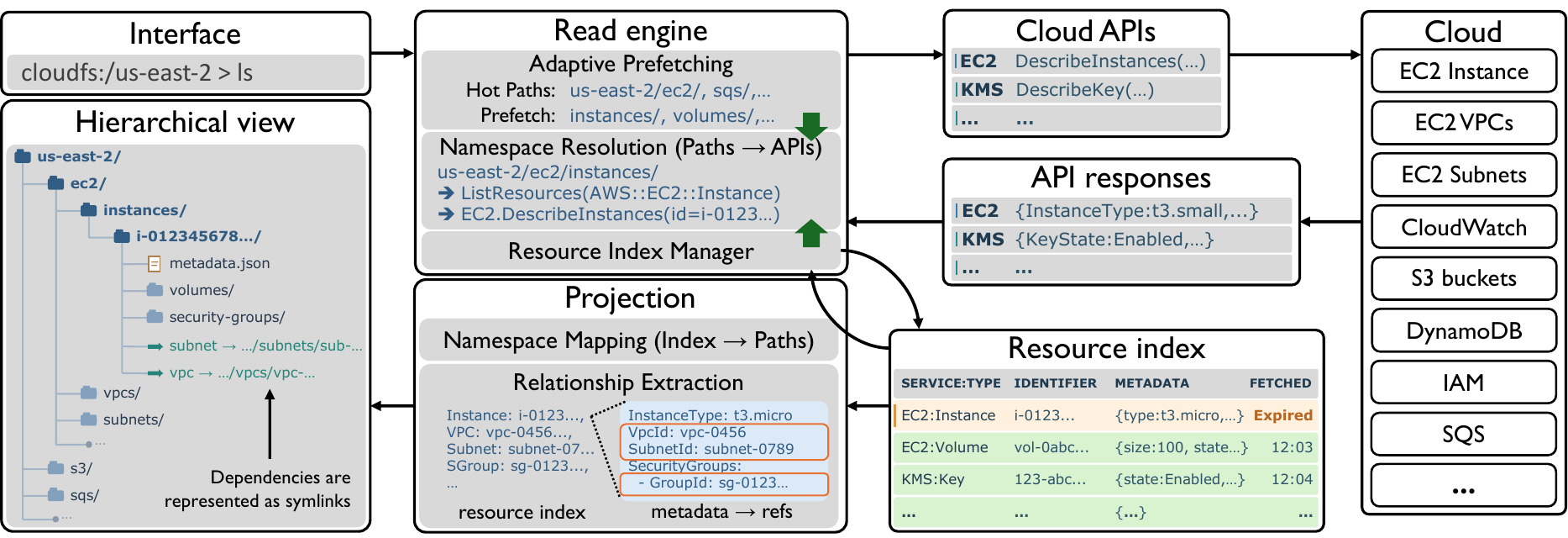}
  \caption{The \sys read path.
  A command resolves a resource path to the API calls needed to list or inspect it.
  The read engine retrieves observations and stores them in a resource index, while background prefetching anticipates subsequent accesses.
  The projection exposes indexed resources and relationships through the hierarchical view.}
  \label{fig:system-reads}
\end{figure*}

The read engine maintains the partial view where the agent is working. It is a \emph{two-level cache} of the cloud.
At the first level, the resource index caches cloud observations.
Resource APIs are request--response only and never tell a client that a resource has changed, so the index can only expire entries and re-read them within rate limits.
At the second level, the agent's context caches the index, as the command outputs the agent has already read; \sys cannot rewrite those outputs, so it invalidates them by notification.
Figure~\ref{fig:system-reads} shows the read path: a command's path is resolved to the API calls that list or inspect it, their responses are stored in the index, and the projection (\S\ref{sec:design-projection}) renders the index as the hierarchical view.
For the first level, we describe how each read is labelled, how reads stay within rate limits, and how the index is filled ahead of the agent; context invalidation then covers the second.

\looseness=-1
\noindent \textbf{Freshness and coverage labels.}
A cache is safe to reason from only if the caller knows the status of every output.
Each indexed listing page, resource record, or sub-resource file stores its retrieval timestamp and source API operation, and is considered \emph{fresh} within a configurable time-to-live (TTL) $T$.
When a command accesses a path, the read engine returns a fresh cached observation at zero API cost.
Otherwise it fetches a live observation within the command's \emph{request budget}, a configurable cap on the API requests one command may issue.
When neither is possible, it returns what it has with an explicit status label:
\input{code-examples/read-listing}
%
\noindent
Unlabelled entries are fresh; the three labels mark a listing that is incomplete, expired, or not yet queried.
Permission and API errors are reported explicitly rather than masked as empty directories, so agents can distinguish errored, unqueried, or unauthorized responses from the absence of resources (\S\ref{sec:bg-hard}).
An unlabelled observation can thus be up to $T$ old, whereas a CLI response is current when it returns: \sys trades this per-call freshness for outputs that state their own age and coverage and that are invalidated when they later change.

\looseness=-1
\noindent \textbf{Staying within rate limits.}
Routing every read through the uniform resource API would quickly exhaust its shared, account-wide quota (\S\ref{sec:bg-hard}).
The read engine reduces this load in two ways.
First, it asks the provider's inventory service (e.g., AWS Resource Explorer~\cite{aws-resource-explorer}) which resource types exist in a region.
Because inventory indexes lag, it uses these \emph{presence hints} only to prioritize live reads.
Second, \sys uses service-specific APIs for frequently accessed services (e.g., EC2 and S3) with higher, independent rate limits.

\looseness=-1
\noindent \textbf{Adaptive prefetching.}
Fetching only on demand would leave the agent waiting on each first access to a path.
During human or agent think time between commands, \emph{adaptive prefetching} therefore uses spare API capacity to populate and refresh the index in the background.
Like an incremental crawler~\cite{crawler1,crawler2,crawler3,crawler4,crawler5}, its scheduler keeps a \emph{discovery table} of known paths, seeded from the static catalog (\S\ref{sec:design-projection}) and extended as reads discover new resources and link targets.
\emph{Hot paths}, the working directory and recently accessed paths, come first and are refreshed shortly before they expire.
A small fixed share of the remaining reads goes to \emph{low-priority paths} that have never been read, so account-wide queries like \code{rel} steadily gain coverage.
The rest go to \emph{prefetch paths}, ranked by observation age and by proximity to the hot paths across directory edges and symbolic links.
A foreground command preempts in-flight background reads, and the scheduler backs off when an API throttles.

\noindent \textbf{Context invalidation.}
Labels describe an output only at the moment it is printed, yet the agent keeps reasoning from that output long afterwards.
It goes out of date in two ways: background reads complete a result that the request budget cut short or that \code{rel} computed over a partial index, and other actors change resources the agent has already read (drift, \S\ref{sec:bg-hard}).
To the agent both are the same event: an output it has read would now differ. \sys therefore proactively \emph{invalidates} such outputs.
Each session keeps its recent read commands together with the output they printed; whenever the index changes, the read engine replays them against the local index and compares the result with what the agent saw.
A replay issues no API request, so it never delays a foreground command.
Each difference is reported once, as a notification ahead of the next command's output: for example, that \code{rel} on a queue now returns two more subscribers, or that a listed security group has gained an ingress rule.


\subsection{Write Engine}
\label{sec:design-write}

\begin{figure}[t]
  \centering
  \includegraphics[width=\columnwidth]{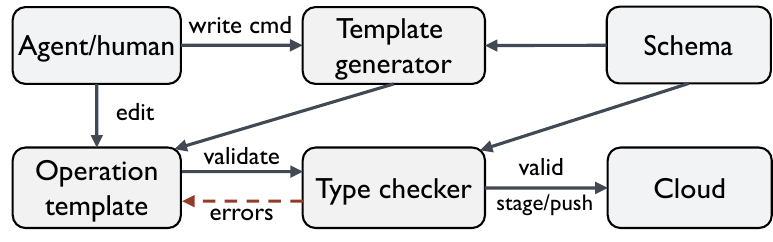}
  \caption{Schema-driven write workflow. Write commands generate editable templates that are validated locally before staging or pushing to the cloud.}
  \label{fig:write-workflow}
\end{figure}


A write executes asynchronously, can fail midway, and may land on a resource that has changed since the agent read it (\S\ref{sec:bg-operations}).
The write engine therefore handles each change as an \emph{optimistically validated, journaled operation}: it stages an action against a resource snapshot, re-checks the resource against that snapshot immediately before execution, and tracks the operation through completion in a persistent action store.
Context invalidation alerts the agent to changes in previously observed state; pre-execution validation blocks writes whose target has drifted, while post-execution read-back verifies the resulting resource state.

\noindent \textbf{Operation templates and type checking.}
Write commands (\code{new}, \code{update}, \code{cp}, \code{rm}) resolve a target path to its resource type and generate an editable \emph{operation template} from the provider schema (Figure~\ref{fig:write-workflow}).
For \code{new}, the template holds typed placeholders; for an existing resource, \sys pre-fills its current configuration and records it as the action's \emph{initial snapshot}:
\input{code-examples/write-staging}
\noindent
Each attribute is annotated with its data type and mutability.
\code{status} type-checks the edited templates locally and lists the staged actions without calling the cloud.

\noindent \textbf{Guarded submission (\code{push}).}
\code{push} applies a selected action (\code{push <id>}) or all staged actions sequentially, stopping at the first failure.
Before submitting an update or deletion, \sys re-reads the target resource and aborts the action as \emph{stale} if any writable property differs from the initial snapshot.
For updates, \sys additionally includes preconditions in the request to reject concurrent changes to the properties being modified.
Before the call, \code{push} logs a unique idempotency client token, the request payload, and the status \code{sent}.

\noindent \textbf{Synchronous completion and read-back.}
\code{push} polls each submitted operation until completion, records its outcome, and re-reads the target resource before returning.
This prevents agents from proceeding while an operation is still in flight, at the cost of blocking.
For updates, \sys compares the resulting state against the intended changes and the initial snapshot, identifying unapplied changes and concurrent modifications to other properties.

\noindent \textbf{Persistent tracking, safe retry, and undo.}
The action store persists client tokens, request tokens, and resource snapshots, allowing \sys to recover operation status after a crash.
To prevent duplicate provisioning, \sys resubmits unacknowledged requests with their original client tokens, resumes polling in-flight operations, and retries failed operations as new requests.
\code{undo <id>} drafts the reverse of a completed action from its operation template and initial snapshot: a delete for a create, a create from the recorded configuration for a delete, and the prior values for an update. The draft is staged like any other action, so the agent can inspect and revise it before \code{push}.
If a staged action fails, \code{push} stops execution without automatically reversing completed actions, allowing the agent to retry or manually undo them.


%% file: tables/commands2.tex
\begin{table}[t]
  \centering
  \small
  \begin{tabularx}{\columnwidth}{@{}lX@{}}
    \toprule
    \textbf{Command} & \textbf{Description} \\
    \midrule
    \multicolumn{2}{@{}l}{\textit{Explore (read-only)}} \\
    \code{cd}, \code{ls}, \code{cat} & Navigate, list, and show configurations. \\
    \code{find}, \code{grep} & Search by name or content. \\
    \code{rel} & Query relationships from the index. \\
    \code{history} & List recorded cloud actions on a path. \\
    \midrule
    \multicolumn{2}{@{}l}{\textit{Stage (local edits only)}} \\
    \code{new}, \code{update}, \code{cp}, \code{rm} & Stage a create, update, copy, or delete. \\
    \code{undo} & Stage the reversal of a completed action. \\
    \code{edit}, \code{drop} & Revise or remove a staged action. \\
    \code{status} & Validate staged actions; show the plan. \\
    \midrule
    \multicolumn{2}{@{}l}{\textit{Apply (changes the cloud)}} \\
    \code{push} & Execute staged actions against the cloud. \\
    \bottomrule
  \end{tabularx}
  \caption{The \sys command interface. Only \code{push} changes cloud resources; staging and applying require a write-enabled session. Standard utilities (e.g., \code{pwd}, \code{stat}) are omitted.}
  \label{tab:commands}
\end{table}

%% file: code-examples/namespace.tex
\begin{codebox}[tree]{\sys namespace}
+- global/                  # regionless services
|  `- iam/users/alice/
|     `- metadata.json      # name, ARN, attached policies
`- us-east-1/               # one directory per region
   +- ec2/
   |  +- instances/i-123/
   |  |  +- metadata.json   # configuration and state
   |  |  `- volumes/        # forward link from record
   |  |     `- (*vol-123 -> /us-east-1/ec2/volumes/vol-123*)
   |  `- volumes/vol-123/
   |     `- metadata.json
   `- s3/pilot-data/        # bucket with sub-resources
      +- (*.versions/*)         # non-current object versions
      `- (*.uploads/*)          # unfinished multipart uploads
\end{codebox}


%% file: code-examples/rel-rbin.tex
\begin{shellbox}{Discovering incoming and cross-service relationships}
\$ rel /us-east-1/ec2/volumes/vol-123
(*/us-east-1/ec2/instances/i-123 -> /us-east-1/ec2/volumes/vol-123*)
  referenced via VolumeId=vol-123
(*/us-east-1/rbin/rules/r-prod -> /us-east-1/ec2/volumes/vol-123*)
  matched via ResourceType=EBS_VOLUME, Tag:Env=prod
\end{shellbox}

%% file: code-examples/read-listing.tex
\begin{shellbox}{Long listing of a service directory}
\$ ls -l /us-east-1/ec2
3 items                  instances/  # fresh (listed < T ago)
100+ items  (*[partial]*)     volumes/    # more pages exist
7 items     (*[stale: 95s]*)  subnets/    # refresh throttled
? items     (*[not checked]*) snapshots/  # not fetched yet
\end{shellbox}


%% file: code-examples/write-staging.tex
\begin{shellbox}{Staging, validating, and pushing an update}
\$ update /us-east-1/sqs/orders
staged: .cfs/staging/02-update-orders.yml
\$ status
 \# ACTION  PATH                   STATE  TIME
 1 new     /us-east-1/sqs/orders  done   14:02:10
 2 update  /us-east-1/sqs/orders  (*valid*)  14:05:32
 3 new     /us-east-1/sqs         draft  14:06:01
\$ push 2
#2 update /us-east-1/sqs/orders: (*done*)
\end{shellbox}
\begin{codebox}[hcl]{Operation template (.cfs/staging/02-update-orders.yml)}
# type: AWS::SQS::Queue | resource: /us-east-1/sqs/orders
MessageRetentionPeriod: 345600        # integer (mutable)
RedrivePolicy:                        # object  (mutable)
  deadLetterTargetArn: "arn:aws:sqs:...:orders-dlq"
  maxReceiveCount: 5
(*VisibilityTimeout: 60*)                 # integer (was 30)
# --- immutable:  QueueName: "orders" ---
# --- read-only:  Arn: "arn:aws:sqs:...:orders" ---
\end{codebox}

%% file: evaluation3.tex
\section{Evaluation}
\label{sec:evaluation}

We evaluate whether shifting infrastructure discovery, state maintenance, and operation management into \sys helps agents explore cloud environments, complete live DevOps tasks, and act reliably under concurrent changes.
Specifically, we answer three questions:
\begin{itemize}
    \item \textbf{RQ1:} Does \sys improve the coverage and speed of infrastructure exploration across environment scales (\S\ref{sec:eval-exploration})?
    \item \textbf{RQ2:} Does \sys improve end-to-end task completion on live DevOps workloads (\S\ref{sec:eval-e2e})?
    \item \textbf{RQ3:} Does \sys improve operational reliability under concurrent infrastructure changes (\S\ref{sec:eval-reliability})?
\end{itemize}
We then ablate \sys's mechanisms (\S\ref{sec:eval-ablation}) and analyze errors and time to task completion across interfaces (\S\ref{sec:eval-analysis}).

\subsection{Benchmarks}
\label{sec:eval-benchmarks}

We use three benchmarks: an exploration suite that runs on an AWS emulator, which lets us scale and vary environments under control, and two operational benchmarks that run on live AWS accounts.

\noindent \textbf{InfraCTF.}
To study exploration in isolation, and to vary environment size and complexity without live-cloud cost, we develop \emph{InfraCTF}, a suite of capture-the-flag (CTF)-styled discovery puzzles that run against a local AWS emulator~\cite{aws-emulator}.
As in security CTFs, unique strings (\emph{flags}) are hidden in the environment, here in the names, descriptions, and tag values of cloud resources.
A submitted flag shows that the agent discovered the resource that carries it and a simple checker scores each trial against an answer key. 

Each environment is a synthetic AWS infrastructure sampled by a parameterized generator.
From 52 templates spanning 21 AWS services and 43 resource types, the generator composes application stacks (e.g., a web tier or a serverless worker), components shared among them, standalone resources, and orphaned leftovers of deleted workloads.
It then plants flags of the form \code{FLAG-XXXXXXXX-XX}, each on one resource chosen uniformly at random.
The infrastructure is deployed into a fresh emulator instance, and the answer key is then derived from the deployed state.

In each trial, the agent has five minutes of read-only access to an infrastructure it has not seen before.
It must submit every flag it finds and, for each flagged resource, its \emph{relations}: the resources it refers to and the resources that refer to it.
It is told neither how many flags exist nor whether a submission is correct.
We evaluate three scales (Table~\ref{tab:infractf-scales}), from tens of resources in two regions to hundreds in eight.
For each scale, we sample 32 infrastructures with different seeds and generator settings, 96 in total.

\begin{table}[t]
\centering
\small
\begin{tabular}{lcccc}
\toprule
Scale & Resources & Regions & Flags & Relations \\
\midrule
Small  & 73  & 2 & 6  & 16 \\
Medium & 211 & 4 & 12 & 30 \\
Large  & 613 & 8 & 24 & 70 \\
\bottomrule
\end{tabular}
\caption{InfraCTF scales. Regions and flags are fixed per scale; resources and relations are means over infrastructures. 
}
\label{tab:infractf-scales}
\end{table}

\noindent \textbf{CloudOpsBench.}
CloudOpsBench~\cite{cloudopsbench} is a public benchmark of 45 AWS operations tasks that remains challenging for frontier models.
Its tasks span decommissioning and cleanup (e.g., removing every resource of a retired project), reconfiguration, repair of broken workloads, and access tightening, and many involve several services and regions.
Each task consists of a setup script that builds the initial state, a natural-language instruction, and an executable grader that checks the final state of the account.
We run all 45 tasks on live AWS with a ten-minute time limit per task.

\noindent \textbf{CloudGym.}
CloudGym~\cite{cloudgym} tests whether agents operate reliably in a shared, live cloud environment that other participants modify while the agent works.
It builds its tasks by converting IaC-Eval~\cite{iaceval} cases into collaborative tasks with concurrent edits.
During a task, a distractor engine watches the cloud state and the agent's API calls, and injects conflicting edits at controlled moments.
A semantic oracle written in Rego then checks that the task is complete and that each conflict was resolved as instructed.
We run 97 CloudGym tasks on live AWS, covering 19 services and 62 resource types.

\subsection{Experimental Setup}
\label{sec:eval-setup}

\input{tables/interfaces}

\noindent \textbf{Implementation.}
We implement \sys in approximately 27K lines of Python using the AWS SDK (boto3), supporting over 150 resource types across 70 services through AWS Cloud Control~\cite{cloudcontrol}.
To mitigate Cloud Control's rate limits, \sys uses service-specific APIs to list 131 resource types and retrieve 29, falling back to Cloud Control on errors.

\noindent\textbf{AI-assisted development.}
We used AI coding agents to assist with implementation and testing.
The authors designed the system, reviewed the code, conducted the evaluation, and verified the experimental results.

\noindent \textbf{Testbeds.}
InfraCTF runs on a local AWS emulator~\cite{aws-emulator}, which implements the AWS API and simulates its behavior. 
Both CloudOpsBench and CloudGym run on live AWS accounts.

\noindent \textbf{Baselines.}
Table~\ref{tab:interfaces} summarizes the evaluated interfaces.
Steampipe~\cite{steampipe} and StackQL~\cite{stackql} expose resources as SQL tables, while Fix Inventory~\cite{fixinventory} exposes a collected resource graph.
Agents using Steampipe, Fix Inventory, and \sys (read), a read-only configuration of \sys, perform writes through AWS CLI.
StackQL supports SQL-based writes, with AWS CLI available for unsupported operations.
\sys uses a 60-second TTL and a request budget of 1000 per command.

\noindent \textbf{Models and metrics.}
We evaluate the latest Claude models available at the time of our experiments (Opus 5.5, Sonnet 5.5, and Haiku 5.5) to study how interface design interacts with model capability.
For InfraCTF, we report the fraction of \emph{flags found} and \emph{relations found} against the ground truth over time.
For CloudOpsBench and CloudGym, we report \emph{task success rate} and \emph{execution time}.

\begin{figure*}[t]
    \centering
    \includegraphics[width=\textwidth]{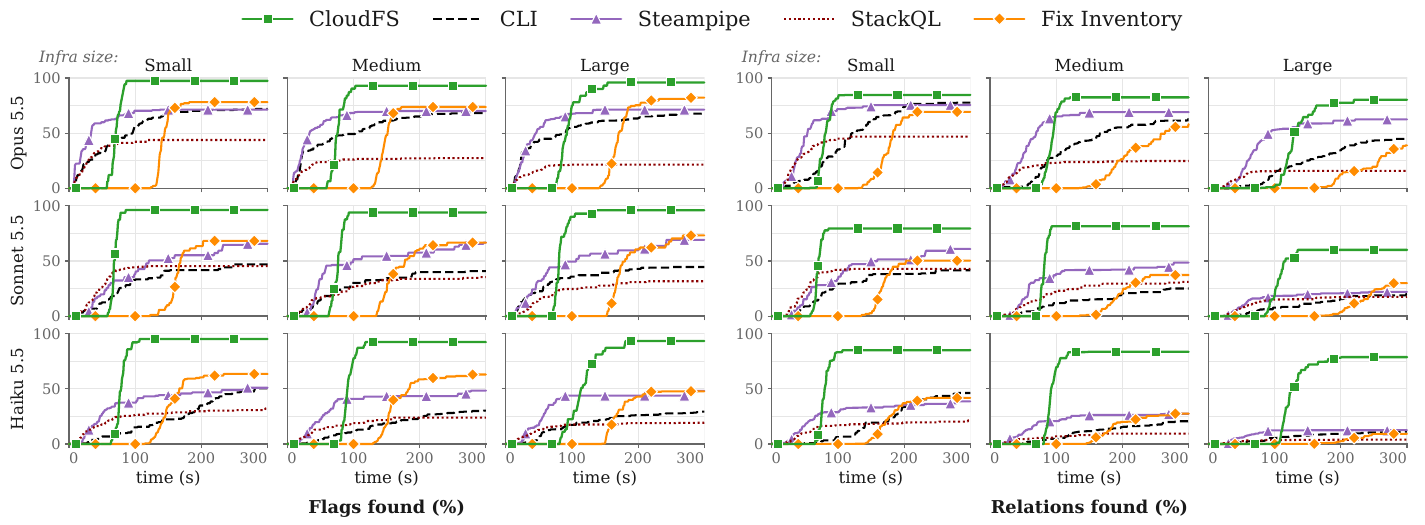}
    \caption{InfraCTF exploration progress over wall-clock time for three models (Opus~5.5, Sonnet~5.5, Haiku~5.5) and three scales (Small, Medium, Large). We compare \sys with the AWS CLI, Steampipe, StackQL, and Fix Inventory on the share of flags found (left) and the share of relations found (right).}
    \label{fig:infractf-overall}
\end{figure*}
\subsection{Infrastructure Exploration}
\label{sec:eval-exploration}
\noindent\textbf{\sys{} finds nearly all flags regardless of model or scale.}
Figure~\ref{fig:infractf-overall} shows, for each model and infrastructure scale, the share of flags found and relations recovered over time.
\sys{} outperforms every baseline on both measures with every model.
\sys{} agents usually open with one recursive search from the root, so every \sys{} curve stays flat for about the first minute and then rises steeply.
Going from Haiku to Opus, the CLI finds nearly twice as many flags, and Steampipe and Fix Inventory improve substantially, yet the \sys{} curves for the three models are almost indistinguishable.
Scale matters less for flags than for relations.
The baselines find a similar share of flags on small and large infrastructures, but they recover fewer relations with each step up in scale.
\sys{} holds steady, with one exception: with Sonnet on the largest infrastructures, the agent stops after reporting relations for only about half of the flags it found.

\noindent\textbf{\sys{} reduces the discovery friction that the baseline tools impose.}
To understand where the gap comes from, we examine the commands the agents issued and the output they received.
A \sys{} agent has to know little in advance.
\sys{} presents the infrastructure as files, so the agent explores it with the commands coding agents are already familiar with, such as \texttt{grep} and \texttt{find} with regular expressions.
A \sys{} agent issues about 20 commands per infrastructure, against about 120 with the CLI.
\sys simplifies cloud interaction through a small set of commands that primarily take resource paths as arguments, whereas baseline agents must know service-specific commands, options, and schemas.
We examine whether agents can construct commands using information exposed by the interface itself.
For \sys, 97\% of the directory names and command options used by agents had already been provided in their instructions or exposed through \sys's hierarchical view.
In contrast, only 17\% of CLI options and field names had been previously exposed.
Thus, \sys enables agents to discover how to interact with the cloud through exploration, reducing their reliance on interface knowledge encoded in the model.
The SQL tools fall in between (52--56\%), and their agents often need to work around the schema.
Steampipe agents most commonly convert whole rows to text and search them, and the error they hit most often is a column name that does not exist. 
Agents using the other interfaces must scan the remaining resources to find out what refers to a given one.
Fix Inventory can follow edges in both directions, yet like the others it recovers fewer incoming relations than outgoing ones with the two smaller models, whereas \sys{} recovers both at the same rate.

\noindent\textbf{Agents terminate prematurely despite incomplete discovery.}
Across all interfaces, agents rarely exhaust their time budget: in 70--100\% of incomplete trials, they voluntarily terminate with at least a minute remaining, despite explicit instructions to find everything.
Because agents cannot reason about resources they have not seen, discovery completeness depends on how much infrastructure the interface exposes before termination.
With the baselines, agents must explicitly enumerate services, regions, or tables; in 94--100\% of incomplete trials, at least one target flag never appeared in any tool output.
\sys{} reduces this proportion to approximately 50\%.
In most remaining incomplete trials, agents discover all target flags but miss some of their relationships.

\subsection{DevOps Task Completion}
\label{sec:eval-e2e}

\begin{figure}[t]
  \centering
  \includegraphics[width=\columnwidth]{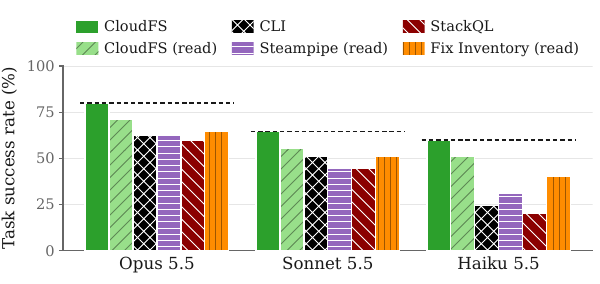}
  \caption{Task success rate on CloudOpsBench for each model. The dashed line marks each model's best result.}
  \label{fig:cob-performance}
\end{figure}

\looseness=-1
\noindent\textbf{\sys{} agents complete the most tasks.}
Figure~\ref{fig:cob-performance} shows the task success rate of each model with each interface.
With every model, \sys{} achieves the highest success rate, and both \sys{} configurations outperform every baseline.
Opus completes substantially more tasks with \sys{} than with any baseline, and Haiku completes more than twice as many as with the AWS CLI.
Among the baselines, Fix Inventory comes closest to \sys{}.
The two SQL interfaces, Steampipe and StackQL, provide no consistent improvement over the CLI alone.

\looseness=-1
\noindent\textbf{Most failures stem from missed dependencies.}
An analysis of the failed attempts shows that agents usually perform the requested change but overlook a dependent resource, for example a retention rule that keeps a deleted machine image restorable, or a service that still relies on a role being retired.
About 5\% of the \sys{} agent's tool calls fail due to incorrect usage (Figure~\ref{fig:interface-errors}).
CLI commands fail at a comparable rate (4\%), but the agent must determine which service APIs to call and in which regions to accomplish the task.
As a result, it enumerates fewer resources, and when it attempts an exhaustive search by iterating over regions, it exceeds the ten-minute limit about twice as often as with \sys{}.
The SQL interfaces avoid such loops but require the agent to know the schema: 10--18\% of its tool calls fail due to incorrect usage, most often because of an unknown column.
Fix Inventory snapshots a fixed set of resource types and metadata, so dependencies outside that set are missing from its graph.
Discovery is not the whole gain: both \sys{} configurations explore the same way, and writing through \sys{} adds a further gain with every model.



\subsection{Operation Reliability}
\label{sec:eval-reliability}


\begin{figure}[t]
    \centering
    \includegraphics[width=\columnwidth]{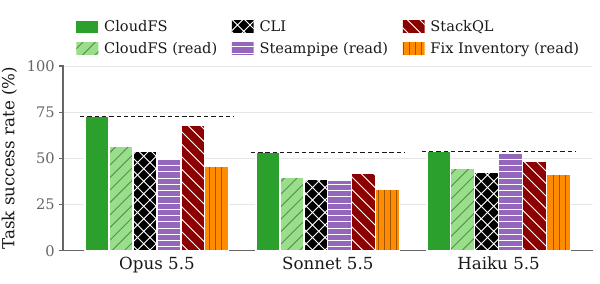}
    \caption{Task success rate on CloudGym cases for each model. The dashed line marks each model's best result.}
    \label{fig:cloudgym-pass}
\end{figure}

\noindent\textbf{\sys{} agents are the most robust to concurrent changes with stronger models.}
As shown in Figure~\ref{fig:cloudgym-pass}, with every model, \sys achieves 1.27--1.38$\times$ the success rate of the CLI and 1.21--1.34$\times$ that of \sys (read).
    Among the baselines, StackQL comes closest with Opus (68\% vs.\ 73\%) and Steampipe with Haiku (53\% vs.\ 54\%).

\noindent\textbf{\sys{} helps agents notice conflicts, but resolving them still relies on the model's reasoning capability.}
\sys's gain over the CLI is smaller with Haiku (1.27$\times$) than with Opus and Sonnet (1.35$\times$ and 1.38$\times$).
    \sys surfaces each conflict, but the model must still decide how to resolve it.

\noindent\textbf{Writing through \sys{} adds a further gain.}
\sys (read) achieves only 1.03--1.05$\times$ the success rate of the CLI, far short of the full \sys. The gap between the two configurations is
    largest with Opus (73\% vs.\ 56\%) and Sonnet (53\% vs.\ 40\%). Analyzing the traces gives the following two reasons.
    First, context invalidation (\S\ref{sec:design-read}) detects cloud state drifts between agent commands and reports them with the next \sys command.
    Since agents never write through \sys in \sys (read) runs, they run fewer \sys commands, so
    fewer drift notifications reach them. Only 45\% of Opus sessions received drift notifications through their next read commands,
    compared with 80\% with the full \sys.
    Second, a CLI create returns the resource as the agent requested it; thus, agents assume the resource is as requested, even if another party changes it right after. With \sys, \code{push} reads the resource back before it returns and reports such changes to the agent.

\noindent\textbf{Example: \code{push} catches two concurrent changes.}
For an example case, the \sys{} agent must create an AWS CodeBuild project that runs as a new IAM role of its own and defines an environment variable.
After the agent creates the project with \code{push}, the read-back does not match the request: a distractor has replaced the project's build environment, removing the variable.
The agent re-adds the variable with an update.
A second distractor then moves the project onto a shared IAM role, and the update's \code{push} reports
    ``changed outside this update since it was planned \ldots{} ServiceRole (was \ldots/DROW3\_codebuild\_role)''.
The agent therefore restores the dedicated IAM role.

\subsection{Ablation Study}
\label{sec:eval-ablation}

\subsubsection{Adaptive Prefetching}

\input{tables/ab-prefetching-v2}

We measure the effectiveness of adaptive prefetching (\S\ref{sec:design-read}) using seeded random walks to ensure reproducible access patterns.
Each walk consists of 150 steps over a large InfraCTF infrastructure on the emulator, entering directories and reading resource records, with 5 seconds between commands.
We replay each walk under three configurations: no prefetching (off), uniform prefetching, and adaptive prefetching.
Uniform prefetching uses the same background API budget as adaptive prefetching but selects paths randomly.
A read is a cache hit if the index already holds a fresh observation within the 60-second TTL.
We vary the background read rate from 0.1 to 50 API calls/s, with 20 walks at each rate.

\noindent \textbf{Adaptive prefetching substantially improves cache hit rates.}
As Table~\ref{tab:prefetch-hit-rate} shows, without prefetching, 50\% of reads hit the cache, primarily due to repeated accesses.
Uniform prefetching provides limited improvement, never exceeding 1.55$\times$ this baseline and reaching 78\% at 50 calls/s.
In contrast, adaptive prefetching rises faster with rate: it reaches 82\% at 5 calls/s, already above uniform at 50 calls/s, and achieves 100\% at 50 calls/s.
At 50 calls/s, over 40\% of its hits occur on previously unvisited paths.

\begin{figure}[t]
    \centering
    \includegraphics[width=\columnwidth]{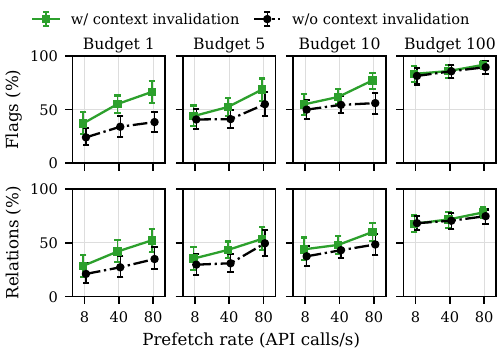}
    \caption{
        Context invalidation on InfraCTF with Haiku 5.5:
576 trials (300\,s each) across 24 infrastructures (75--640 resources).
Points denote means across infrastructures; error bars show 95\% bootstrap CIs (2,000 resamples).
    }
    \label{fig:ablation-invalidation}
\end{figure}

\subsubsection{Context Invalidation}
\noindent \textbf{Context invalidation improves discovery under constrained request budgets.}
Context invalidation notifies the agent when an output it has already read would now differ.
We further evaluate Haiku on InfraCTF with invalidation on and off, varying the request budget, which controls how incomplete outputs are, and the background read rate, which controls how quickly they are completed.
As shown in Figure~\ref{fig:ablation-invalidation}, with a budget of 1, invalidation raises the share of flags found at every read rate, and the gain widens with the rate. 
Faster background reads complete more outputs, and invalidation is what delivers them to the agent.
Relations follow the same trend with a smaller gap.
With a budget of 100, commands return complete outputs in the first place, and the two configurations perform the same, so the gain comes from recovering incomplete outputs.
The main experiments use a budget of 1000, at which InfraCTF commands also return complete outputs; invalidation matters when they cannot, as under the rate limits of a live account.
Even at 80 API calls/s, a budget of 1 stays below a budget of 100 (66\% vs.\ 91\% of flags), because agents often terminate early and a notification reaches them only if they are still working on the task.

\subsection{Analysis}
\label{sec:eval-analysis}

\begin{figure}[t]
    \centering
    \includegraphics[width=\columnwidth]{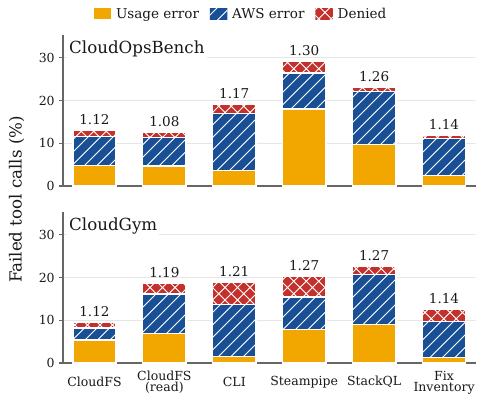}
    \caption{Share of the agent's tool calls that fail with each interface, by cause. Numbers above the bars show the number of turns taken to recover from the error.}
    \label{fig:interface-errors}
\end{figure}

\looseness=-1
\noindent\textbf{Tool call errors.}
We count a tool call as failed if the agent harness reports an error, such as a non-zero exit status of a shell command, or if its output contains an error message from the interface or the cloud, and we classify failures by cause.
A \emph{usage error} is rejected by the interface itself, such as a malformed command or an unknown column; an \emph{AWS error} is rejected by AWS; and a call is \emph{denied} when the request lacks permission, through an IAM authorization error or the benchmark's sandbox policy.
As shown in Figure~\ref{fig:interface-errors}, in CloudGym, agents using \sys have the lowest error rate, about half that of \sys (read), so the difference comes from the write engine.
    \sys agents make more usage errors than CLI agents, but the drop in AWS errors outweighs them.
    For the other interfaces, about 40\% of write failures are AWS errors reporting that a resource is not ready, such as
    \code{ResourceConflictException} on a Lambda function that is still updating.
    The agent assumed that an earlier asynchronous operation had finished and that the next operation was safe to run.
    \sys avoids these errors: its write engine sends one cloud change at a time
    and returns only after AWS reports that the change finished and \sys has read the resource back.

\input{tables/efficiency-v2}

\noindent\textbf{Wall-clock time.}
Table~\ref{tab:interface-time} reports the wall-clock time per task.
\sys{} incurs higher execution latency because its write engine waits to confirm each operation's completion; the agent reasons about its outcome before proceeding.
In CloudGym, waiting for operation completion accounts for 44\% of the wall-clock time; excluding this overhead, \sys has comparable execution times to the other interfaces.
In exchange, \sys has a lower error rate and a higher task success rate.


%% file: tables/interfaces.tex
\begin{table}[t]
  \centering
  \setlength{\tabcolsep}{5pt}
  \begin{tabular}{@{}llcc@{}}
    \toprule
    \textbf{Interface} & \textbf{Representation} & \textbf{Read} & \textbf{Write} \\
    \midrule
    AWS CLI~\cite{awscli} & Per-service JSON & $\bullet$ & $\bullet$ \\
    Steampipe~\cite{steampipe} & SQL tables & $\bullet$ & $\circ$ \\
    StackQL~\cite{stackql} & SQL tables & $\bullet$ & $\bullet$ \\
    Fix Inventory~\cite{fixinventory} & Resource graph & $\bullet$ & $\circ$ \\
    \midrule
    \sys (read)   & Hierarchical view & $\bullet$ & $\circ$ \\
    \sys (full)   & Hierarchical view & $\bullet$ & $\bullet$ \\
    \bottomrule
  \end{tabular}
  \caption{
  Evaluated cloud interfaces and their native read/write support ($\bullet$: supported; $\circ$: unsupported). 
  Read-only interfaces use the AWS CLI for writes.
  }
  \label{tab:interfaces}
\end{table}

%% file: tables/ab-prefetching-v2.tex
\begin{table}[t]
  \centering
  \small
  \setlength{\tabcolsep}{4pt}
  \begin{tabular}{@{}lcccccccc@{}}
    \toprule
    & \multicolumn{8}{c}{Prefetch rate (API calls/s)} \\
    \cmidrule(l){2-9}
    & 0 & 0.1 & 0.5 & 1 & 2 & 5 & 10 & 50 \\
    \midrule
    off & 50.0 & -- & -- & -- & -- & -- & -- & -- \\
    uniform & -- & 51.5 & 51.2 & 51.7 & 54.1 & 51.1 & 57.6 & 77.7 \\
    \textbf{adaptive} & -- & \textbf{54.6} & \textbf{55.7} & \textbf{60.4} & \textbf{66.7} & \textbf{81.8} & \textbf{92.9} & \textbf{100.0} \\
    \bottomrule
  \end{tabular}
  \caption{Cache hit rate (\%) by prefetching policy and rate, median over 20 walks per rate.}
  \label{tab:prefetch-hit-rate}
\end{table}

%% file: tables/efficiency-v2.tex
\begin{table}[t]
  \centering
  \small
  \begin{tabular}{lcc}
    \toprule
    Interface & CloudOpsBench & CloudGym \\
    \midrule
    \sys{}               & 3.4 & 3.4 \\
    \sys{} (read)        & 3.2 & 2.0 \\
    \midrule
    CLI                  & 4.0 & 1.9 \\
    Steampipe (read)     & 2.9 & 1.8 \\
    StackQL              & 4.0 & 2.3 \\
    Fix Inventory (read) & 3.3 & 2.2 \\
    \bottomrule
  \end{tabular}
  \caption{Mean wall-clock time per task in minutes for each interface, averaged over the three models.}
  \label{tab:interface-time}
\end{table}

%% file: discussion.tex
\section{Discussion}
\label{sec:discussion}


\noindent \textbf{Read coverage.}
\sys exposes resources and their configuration, not their contents: S3 objects, database rows, and queue messages remain with data-plane tools, which already handle their size and sensitivity.
\sys extracts relationships from resource configurations and therefore cannot discover dependencies encoded only in application code or runtime behavior, such as an application accessing a hard-coded S3 bucket.
A resource without incoming links may therefore still be in use; mining audit and flow logs for such references is a natural extension.
Coverage labels report what \sys has not yet read, but the agent decides when to stop exploring, and agents often stop early (\S\ref{sec:eval-exploration}).

\noindent \textbf{Write coverage.}
The write engine supports create, update, and delete through the uniform resource API.
Imperative operations, such as rebooting an instance, purging a queue, or failing over a database, stay on the native CLI.
\code{undo} restores configuration but not data: blocks on a deleted volume, objects in a deleted bucket, and messages in a deleted queue are not recovered, and a recreated resource receives a new identifier, so references held outside \sys must be updated.
An undo can be automatically drafted and staged for revision.
For a sequence of dependent actions, the draft can fail at \code{push}, for example when a later resource still references the one being removed; ordering such reversals automatically is future work.
Staging checks that a change is valid, not that it is safe: a valid change can still be destructive, and \code{push} is the natural point to enforce policy checks or human approval.

\noindent \textbf{Generality and agent overhead.}
We implement \sys on AWS, but its design is agnostic to cloud providers. 
Other cloud platforms provide similar resource management APIs and machine-readable schemas, such as Azure Resource Manager~\cite{azrm}.
Our evaluation combines controlled stress testing on synthetic infrastructures with two operational benchmarks on live AWS, covering diverse scales and tasks.
Further evaluation on production deployments would help establish generalizability to real-world workload patterns.
\sys agents take longer, 
because the write engine waits for each change to complete, but they fail fewer operations and complete more tasks (\S\ref{sec:eval-analysis}).
On CloudGym and CloudOpsBench, \sys agents cost more. With Opus 5.5, a \sys run costs \$0.16 more on average per task, compared to CLI. 


%% file: related.tex
\section{Related Work}
\label{sec:related}

\noindent \textbf{Cloud management interfaces.}
Beyond the CLIs~\cite{awscli}, query tools~\cite{fixinventory,steampipe,stackql}, and IaC frameworks~\cite{terraform,pulumi,opentofu}, the now-archived Puppet Wash~\cite{wash} mounts a few resource types as a FUSE tree for human browsing, without freshness or coverage labels, cross-service relationships, or managed changes.
Kubernetes-style control planes~\cite{crossplane,ack} and IaC tools for writes~\cite{terraformer,lilac,yang2026interactiveclarificationcloudinfrastructureascode}, drift~\cite{nsync,riva,state_drift_defects_fse24}, and checking~\cite{zodiac,terrafault} center on declared state.
In contrast, \sys{} enables agents to explore and operate directly on live infrastructure without requiring a declaration of desired state.

\noindent \textbf{Cloud agents and execution frameworks.}
LLM agents for incident diagnosis and remediation~\cite{RCACopilot_eurosys24,RCAgent_CIKM24,Flow_of_Action_www25,stratus} improve the agent over fixed interfaces; \sys instead redesigns the interface beneath an unmodified agent.
CloudWeaver~\cite{cloudweaver} coordinates multi-actor API calls beneath cloud interfaces; \sys is the complementary agent-facing layer above.
Agent execution frameworks~\cite{goex2024,SagaLLM2025,Atomix2026,cordon2026} treat tool calls as opaque, relying on hand-written inverses, LLM-synthesized compensations, or buffered effects; \sys leverages uniform provider schemas for validation and combines them with journaled snapshots to derive revert actions.

\noindent \textbf{Agent interfaces and context management.}
Tool interfaces shape agent reliability as much as the model~\cite{yang2024swe,wang2024openhands}, yet cloud MCP servers~\cite{awsmcp,ghoshal-etal-2026-scaling} expose each API as an independent tool and gateways~\cite{mcpgateway2026} only choose which tools enter the context; neither offers a navigable view or an operation lifecycle.
Prior systems page agent context~\cite{packer2023memgpt}, organize it as a file hierarchy~\cite{xu2025contextagenticfileabstraction,openviking,hsu2026organizeretrievehierarchicalmemory}, stage and snapshot local file changes~\cite{yolofs}, or keep observations coherent~\cite{concord2026}.
Inspired by filesystem abstractions, \sys{} provides agents with a familiar, navigable view of live cloud state while managing observation gaps through adaptive prefetching, freshness and coverage annotations, and context invalidation.

%% file: conclusion.tex
\section{Conclusion}
\label{sec:conclusion}

We presented \sys, an agent-native cloud interface that maintains a navigable view of live state and tracks the lifecycle of cloud operations.
\sys projects resources and cross-service relationships into a hierarchy explored with familiar shell commands; keeps this partial view current via adaptive prefetching, freshness and coverage labels, and context invalidation; and executes changes through schema-validated staging and persistent tracking.
Across three benchmarks and three models, \sys outperforms CLI, SQL, and graph-based interfaces in exploration, task completion, and reliability under concurrent changes.